\documentclass[conference]{IEEEtran}
\IEEEoverridecommandlockouts
\usepackage{cite}
\usepackage{amsmath,amssymb,amsfonts}
\usepackage{algorithmic}
\usepackage{graphicx}
\usepackage{textcomp}
\usepackage{xcolor}
\usepackage[acronym]{glossaries}
\usepackage{multirow}
\usepackage[font=small]{caption}
\usepackage{booktabs}
\usepackage{subcaption}
\usepackage{makecell}
\usepackage{threeparttable}

\def\BibTeX{{\rm B\kern-.05em{\sc i\kern-.025em b}\kern-.08em
    T\kern-.1667em\lower.7ex\hbox{E}\kern-.125emX}}

\begin{document}

\title{Quantization-Aware Non-Linear Primitives:\\ A Self-Contained RVV ISA Extension for\\ AI Inference}

%%%%%%%%%%%%%%%%%%%%%%%%%%%%%%%%%%
%%            AUTHORS           %%
%%%%%%%%%%%%%%%%%%%%%%%%%%%%%%%%%%

\author{
  Danilo Cammarata\textsuperscript{1},
  Francesco Murande \textsuperscript{1},
  Hong Pang \textsuperscript{1},
  Arpan Suravi Prasad \textsuperscript{1},
  Angelo Garofalo\textsuperscript{2},
  Luca Benini\textsuperscript{1,2} \\
  \textsuperscript{1}\textit{ETH Zurich, Zurich, Switzerland},
  \textsuperscript{2}\textit{Università di Bologna, Bologna, Italy} \\
  \{dcammarata, hopang, prasad, lbenini\}@iis.ee.ethz.ch, fmurande@student.ethz.ch, angelo.garofalo@unibo.it
}
% \author{Authors hidden for double-blind review}
%%%%%%%%%%%%%%%%%%%%%%%%%%%%%%%%%%
%%          PAPER FILES         %%
%%%%%%%%%%%%%%%%%%%%%%%%%%%%%%%%%%

\maketitle

\newcommand\red[1]{\textcolor{red}{#1}\PackageWarning{}{#1!}}
\newcommand\green[1]{\textcolor{green}{#1}\PackageWarning{}{#1!}}
\newcommand\blue[1]{\textcolor{blue}{#1}\PackageWarning{}{#1!}}
% \linespread{0.99}

\newcommand{\MaxUtilQuad}     {{99.9\%}}
\newcommand{\MaxUtilEight}    {{99.4\%}}
\newcommand{\MaxUtilSixTeen}  {{96.9\%}}
\newcommand{\MaxUtil}         {{99.97\%}}
\newcommand{\PerfGain}        {{33\%}}
\newcommand{\AreaGain}        {{9\%}}
\newcommand{\PowerGain}       {{8\%}}
\newcommand{\MaxFreq}         {{890}}
\newcommand{\OpFreq}          {{700}}
\newcommand{\AxonFreq}        {{550}}
\newcommand{\OpenGeMMFreq}    {{200}}

% --- Sorted alphabetically by acronym ---
\newacronym{au}{AU}{arithmetic unit}
\newacronym{bert}{BERT}{Bidirectional Encoder Representations from Transformers}
\newacronym{bf16}{BF16}{Brain Floating Point}
\newacronym{ce}{CE}{compute element}
\newacronym{ci}{CI}{confidence interval}
\newacronym{cnn}{CNN}{convolutional neural network}
\newacronym{cordic}{CORDIC}{coordinate rotation digital computer}
\newacronym{csr}{CSR}{control and status register}
\newacronym{deit}{DeiT}{Data-efficient Image Transformers}
\newacronym{dma}{DMA}{direct memory access}
\newacronym{dmr}{DMR}{dual modular redundancy}
\newacronym{dtr}{DTR}{dual temporal redundancy}
\newacronym{due}{DUE}{detectable unrecoverable error}
\newacronym{dut}{DUT}{device under test}
\newacronym{ecc}{ECC}{error correction codes}
\newacronym{ff}{FF}{flip-flop}
\newacronym[firstplural={first-in, first-out (FIFO) buffers},longplural={first-in, first-out buffers}]{fifo}{FIFO}{first-in, first-out}
\newacronym{fma}{FMA}{fused multiply-add}
\newacronym{fp}{FP}{floating point}
\newacronym{fp8}{FP8}{8-bit floating-point}
\newacronym{fp16}{FP16}{16-bit floating-point}
\newacronym{fp32}{FP32}{32-bit floating-point}
\newacronym{fpga}{FPGA}{field-programmable gate array}
\newacronym{fpu}{FPU}{floating-point unit}
\newacronym{fsm}{FSM}{finite-state machine}
\newacronym{ge}{GE}{gate equivalent}
\newacronym{gelu}{GeLU}{Gaussian error linear unit}
\newacronym{gemm}{GEMM}{general matrix multiplication}
\newacronym{gpio}{GPIO}{general purpose input/output}
\newacronym{gpu}{GPU}{graphics processing unit}
\newacronym{hci}{HCI}{heterogeneous cluster interconnect}
\newacronym{hpc}{HPC}{high-performance computing}
\newacronym{hwpe}{HWPE}{hardware processing engine}
\newacronym{int4}{INT4}{4-bit integer}
\newacronym{int8}{INT8}{8-bit integer}
\newacronym{is}{IS}{input stationary}
\newacronym{isa}{ISA}{instruction set architecture}
\newacronym{kge}{kGE}{kilo gate equivalents}
\newacronym{llm}{LLM}{large language model}
\newacronym{lsu}{LSU}{load-store unit}
\newacronym{mac}{MAC}{multiply-accumulate}
\newacronym{matmul}{MatMul}{matrix multiplication}
\newacronym{mftf}{MFTF}{mean fluence to failure}
\newacronym{ml}{ML}{machine learning}
\newacronym{mrf}{MRF}{matrix register file}
\newacronym{mttf}{MTTF}{mean time to failure}
\newacronym{nlp}{NLP}{natural language processing}
\newacronym{npu}{NPU}{neural processing unit}
\newacronym{odrg}{ODRG}{on-demand redundancy grouping}
\newacronym{os}{OS}{output stationary}
\newacronym{pcb}{PCB}{printed circuit board}
\newacronym{pdk}{PDK}{process design kit}
\newacronym{pe}{PE}{processing element}
\newacronym{ppa}{PPA}{power, performance, and area}
\newacronym{pulp}{PULP}{parallel ultra-low power}
\newacronym{pwl}{PWL}{piecewise linear}
\newacronym{pwpa}{PWPA}{piecewise polynomial approximation}
\newacronym{relu}{ReLU}{rectified linear unit}
\newacronym{rf}{RF}{register file}
\newacronym{rhbd}{RHBD}{radiation hardened by design}
\newacronym{rmsnorm}{RMSNorm}{root mean square layer normalization}
\newacronym{roberta}{RoBERTa}{Robustly Optimized BERT Approach}
\newacronym{rpi}{RPi}{Raspberry Pi}
\newacronym{rtl}{RTL}{register transfer level}
\newacronym{rvv}{RVV}{RISC-V vector}
\newacronym{sa}{SA}{systolic array}
\newacronym{sdc}{SDC}{silent data corruption}
\newacronym{sdotp}{SDOTP}{sum of dot product}
\newacronym{secded}{SECDED}{single error correction, double error detection}
\newacronym{see}{SEE}{single-event effect}
\newacronym{sefi}{SEFI}{single-event functional interrupt}
\newacronym{sel}{SEL}{single-event latchup}
\newacronym{set}{SET}{single-event transient}
\newacronym{seu}{SEU}{single-event upset}
\newacronym{sfu}{SFU}{special function unit}
\newacronym{silu}{SiLU}{sigmoid linear unit}
\newacronym{soc}{SoC}{system-on-chip}
\newacronym{sram}{SRAM}{static random-access memory}
\newacronym{tcdm}{TCDM}{tightly coupled data memory}
\newacronym{tcls}{TCLS}{triple-core lockstep}
\newacronym{tid}{TID}{total ionizing dose}
\newacronym{tmr}{TMR}{triple modular redundancy}
\newacronym{tpu}{TPU}{tensor processing unit}
\newacronym{tt}{TT}{typical-typical}
\newacronym{udma}{$\mu$DMA}{I/O DMA}
\newacronym{ulp}{ULP}{unit in the last place}
\newacronym{vau}{VAU}{vector arithmetic unit}
\newacronym{vit}{ViT}{vision transformer}
\newacronym{vrf}{VRF}{vector register file}
\newacronym{wdt}{WDT}{watchdog timer}
\newacronym{ws}{WS}{weight stationary}
\newacronym{xif}{XIF}{OpenHW Group CORE-V-X interface}

\begin{abstract}
Aggressive quantization and massively parallel tensor engines accelerate linear operations (\gls{gemm}) in AI inference, increasing the relative importance of non-\gls{gemm} operators such as non-linearities. 
As the set of non-linear functions in AI models keeps evolving, addressing this bottleneck requires programmable solutions that retain both flexibility and acceleration. 
However, existing programmable solutions present limitations: some target a single function, others require \glspl{csr} to configure execution, and those that do account for quantization derive their precision allocation empirically, per function and per model, without offering a transferable operator-level criterion. 
To close this gap, we propose a self-contained \gls{rvv} \gls{isa} extension for seven non-linear primitives across FP32, BF16, and FP16, guided by precision targets set by the storage format for quantized inference and validated against a high-precision \textit{mpmath} reference across multiple datatypes. 
We validate our approximations end-to-end on RoBERTa, DeiT-Tiny, and Qwen2-0.5B, where task-level accuracy loss stays under 1\% compared to exact functions, while our \gls{isa} extension delivers $1.05\times$--$3.45\times$ speedup over optimized \gls{rvv} software baselines. Energy and area costs lead the state-of-the-art for flexible non-linear function acceleration, achieving 2.4 pJ/Op in a 12 nm node and only 25 kGE area overhead per \gls{fpu} by reusing existing \gls{fpu} sub-units in parallel.
\end{abstract}


% Source files
\section{Introduction} 
\label{sec:01_introduction}

% Algorithms Table for Section II
\begin{table*}[ht]
\centering
\renewcommand{\arraystretch}{1.4}
\label{tab:approx}
\begin{tabular}{|c|c|c|c|c|c|}
\hline
Functions & Algorithm & Equations & \multicolumn{3}{c|}{Constants} \\
\hline
\multicolumn{3}{|c|}{} & FP32 & BF16 & FP16 \\
\hline
\texttt{exp}   & Schraudolph          & \makecell[l]{$y = \mathrm{float}(\lfloor B + A \cdot x \rfloor)$}                                                                        & \makecell[c]{$A$=0x4B38AA3B \\ $B$=0x4E7DE250} & \makecell[c]{$A$=0x4339 \\ $B$=0x467E} & \makecell[c]{$A$=0x65C5 \\ $B$=0x7380} \\
\hline
\texttt{cosh}  & \makecell[c]{Modified \\ Schraudolph} & \makecell[l]{$y = \mathrm{float}(\lfloor B + A \cdot x \rfloor) +\mathrm{float}(\lfloor B - A \cdot x \rfloor)$} & \makecell[c]{$A$=0x4B38AA3B \\ $B$=0x4E7BDF00} & \makecell[c]{$A$=0x4339 \\ $B$=0x467C} & \makecell[c]{$A$=0x65C5 \\ $B$=0x72FB} \\
\hline
\texttt{rsqrt} & Quake III          & \makecell[l]{$y_0 = \mathrm{float}({K} - \mathrm{int}(x \gg 1))$ \\ $y_n = y_{n-1} \cdot (1.5 - 0.5 \cdot x \cdot y_{n-1}^2)$} & $K$=0x5F375928 & $K$=0x5F37 & $K$=0x59BA \\
\hline
\texttt{rec}   & Modified Quake III & \makecell[l]{$y_0 = \mathrm{float}({K} - \mathrm{int}(x))$         \\ $y_n = y_{n-1} \cdot (2 - x \cdot y_{n-1})$}               & $K$=0x7EFFFFFF & $K$=0x7EFF & $K$=0x77FF \\
\hline
\texttt{sin/cos} & \makecell[c]{Domain reduction \\ + Chebyshev } & \makecell[l]{$k = \mathrm{round}(x \cdot \tfrac{2}{\pi})$, $r = x - k \tfrac{\pi}{2}$ \\ $c_0 = 1 + C_2 r^2$, $s_0 = r(1 + S_3 r^2)$ \\ $k_{\text{cos}} = k, \ k_{\text{sin}} = k - 1$ \\ $b_0 = k_{\text{func}} \text{ \& } 1, \ b_1 = (k_{\text{func}} \gg 1) \text{ \& } 1$ \\ $y = (1 - 2(b_0 \oplus b_1)) \cdot (c_0 + b_0(s_0 - c_0))$} & \makecell[c]{$C_2$=0xBEFE4F76 \\ $S_3$=0xBE2A0903} & \makecell[c]{$C_2$=0xBEFE \\ $S_3$=0xBE2A} & \makecell[c]{$C_2$=0xB7F0 \\ $S_3$=0xB150} \\
\hline
\texttt{tanh}  & \makecell[c]{Piecewise \\ Chebyshev} & \makecell[l]{$y = A \cdot x^2 + B \cdot x + C$ \\ clamped to $\pm1$ for $|x| \ge 2$} & \makecell[c]{$A$=0x3CD981F2 \\ $B$=0xBE69C8AC \\ $C$=0x3F7A84B9} & \makecell[c]{$A$=0x3CDA \\ $B$=0xBE6A \\ $C$=0x3F7B} & \makecell[c]{$A$=0x266C \\ $B$=0xB34E \\ $C$=0x3BD4} \\
\hline
\end{tabular}
\caption{Selected algorithms with their corresponding constants for the supported non-linear functions.}
\label{tab:approx}
\end{table*}

Minimizing memory footprint and energy consumption is critical for efficient AI inference on resource-constrained edge devices~\cite{inference}.
Quantization~\cite{1bit} successfully addresses this challenge by representing data in low-precision formats~\cite{m2xfp}~\cite{p3109}.
Specifically, several models~\cite{models} store weights and activations in a low-precision storage format (FP8, INT8, INT4) to reduce memory transfers and footprint~\cite{memory}, while accumulating and applying non-linear operators in a high-precision compute format (FP32, BF16, FP16) to retain accuracy.
Combined with architectures exploiting data-level parallelism~\cite{silvano2025survey}, quantization significantly speeds up \gls{gemm} operations, making non-GEMM operators an emerging bottleneck that accounts for up to 76.7\% of end-to-end inference latency in Llama 3~\cite{nongemm}.

Among these operations, non-linear functions remain costly (over 26\% of total latency in GPT2 models~\cite{nongemm}), appearing in normalization layers (\texttt{rsqrt}), positional embeddings (trigonometric functions), and activation functions. 
The latter span a more diverse, fast-evolving landscape due to the diminishing benefits of \gls{relu} on modern AI models~\cite{dyingrelu}: \gls{gelu}~\cite{gelu} involves \texttt{tanh}, while \gls{silu}~\cite{silu} and Softmax~\cite{softmax} involve \texttt{exp} and \texttt{rec}.
This diversification and evolution favors programmable over fixed-function acceleration, for which non-linear primitives provide a reusable, stable foundation.

Both academia and industry have proposed programmable solutions to accelerate these operators, and RISC-V's open and extensible \gls{isa} model is particularly well suited to accommodate such flexibility.
PACE~\cite{pace} implements non-uniform piecewise polynomial approximation via \gls{csr}-based scalar instructions. 
Vexp~\cite{vexp} instead introduces a single, self-contained packed-SIMD instruction for BF16 exponentiation, employing Schraudolph's algorithm. 
However, scalar and packed-SIMD execution limit achievable throughput and energy efficiency compared to vector architectures, which exploit data-level parallelism~\cite{vector}; we therefore focus on \gls{rvv}-based solutions. 
Flex-SFU~\cite{flexsfu} proposes \gls{csr}-based instructions similar to PACE, but implemented on an \gls{rvv} architecture. 
Bavier et al.~\cite{bavier}, instead, offer vectorized non-linear software routines that fully exploit \gls{rvv} capabilities without any \gls{isa} modifications. 
However, none of these works provides a self-contained \gls{rvv} extension for multiple non-linear functions: Vexp targets a single function, PACE and Flex-SFU require additional \glspl{csr}, which introduce instruction overhead~\cite{schuiki}, are known to trigger pipeline flushes in out-of-order cores~\cite{gottschall}, and are harder for compilers to optimize~\cite{adit}; and Bavier et al. provide a software-only solution.

Furthermore, some recent works exploit the precision tolerance of non-linear operators for quantized AI inference. 
For instance, APEX~\cite{apex} and LUT-APP~\cite{lutapp} empirically re-derive their precision allocation per function and per model, but offer no explicit operator-level criterion beyond their evaluated set.
Hence, we observe that quantized AI models' approximations are driven by the precision of the storage format rather than high numerical accuracy, as it sets a natural noise floor for the tolerable approximation error. 

This motivates us to present a set of self-contained \gls{rvv} non-linear primitive instructions, including \texttt{rsqrt}, \texttt{sin}, \texttt{cos}, \texttt{exp}, \texttt{cosh}, \texttt{tanh}, \texttt{rec} operating at compute formats (FP32, BF16, FP16), and designed for quantization-aware approximations.
After defining the precision target set by the storage format (FP8, INT8, INT4), we discard algorithms that miss it across every storage format and, among the rest, select those with minimal hardware cost, deriving format-specific constants where needed.
Since the target is a local, worst-case criterion that does not bound task-level accuracy, we further validate all approximations empirically on three quantized end-to-end inference models (RoBERTa~\cite{bert}, DeiT-Tiny~\cite{deit}, Qwen2-0.5B~\cite{qwen}).
Then, we extend the \gls{rvv} \gls{isa} with our new instructions, and implement them on the open-source Spatz~\cite{spatz} vector core targeting high throughput and minimal area overhead by reusing existing \glspl{fpu} and exploiting multiple \glspl{fpu} sub-units in parallel.

We summarize our key contributions as follows:
\begin{itemize}
    \item A general, primitive-level, quantization-aware precision target for non-linear approximations, used to guide algorithm selection and screen the remaining primitives, complemented by end-to-end validation on three quantized inference models (RoBERTa, DeiT-Tiny, Qwen2-0.5B), where task-level accuracy loss stays under 1\%.
    \item A self-contained \gls{rvv} \gls{isa} extension for quantization-aware approximation, providing a $ 1.05\times$ -- $ 3.45\times$ speedup over an optimized \gls{rvv} software baseline.
    \item An efficient microarchitecture reusing multiple sub-units of the existing vector arithmetic unit in parallel, delivering up to 2.4 pJ/Op at a 25 kGE area overhead per \gls{fpu}, at 1.2~GHz and 0.8~V in the GF12LP+ technology.
\end{itemize}
\section{Approximation Algorithms} 
\label{sec:02_PrecisionSuff}

\begin{figure*}[h]
    \centering
    \includegraphics[width=1\textwidth]{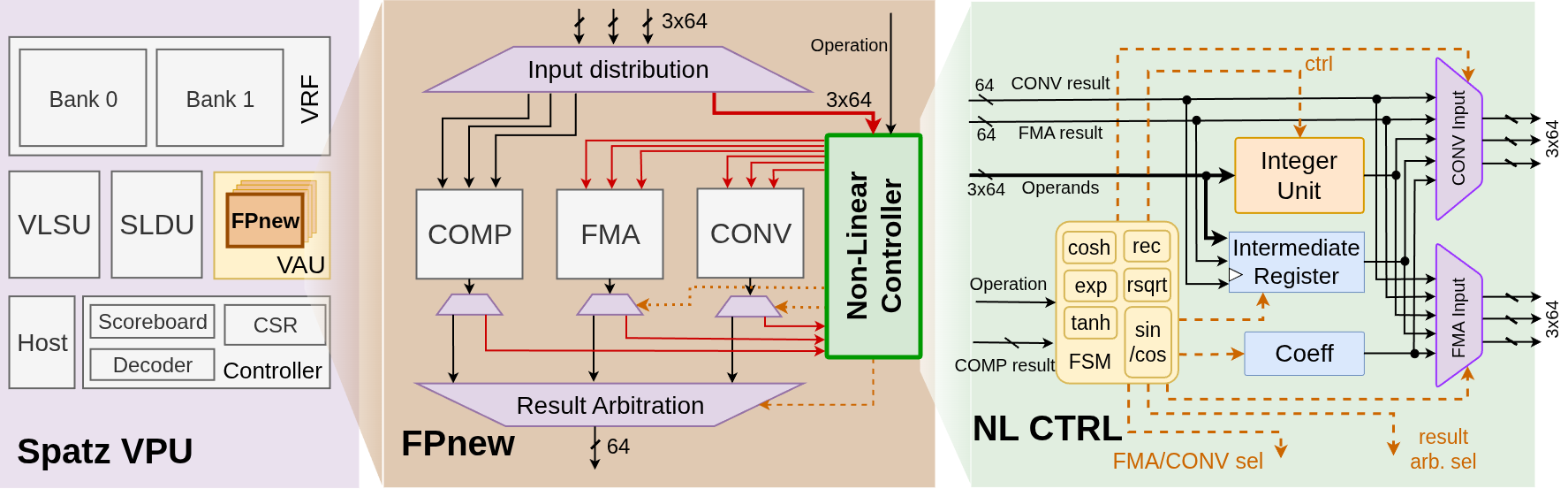}
    \caption{On the left, the architecture of the four-lane Spatz vector unit. In the middle, a 64-bit SIMD FPnew with its three opgroups (COMP for comparisons, FMA for fused multiply-adds, CONV for conversions) and the non-linear controller. On the right, the details of the non-linear controller, orchestrating \textit{operand selection}, \textit{operation selection}, and \textit{state advancement}. We left uncoloured the existing unmodified blocks.}
    \label{fig:archit}
\end{figure*}

\subsection{Precision Target}
\label{subsec:analysis}
In quantized inference, both quantization error and non-linear approximation affect accuracy.
Non-linear functions typically operate at high-precision compute format, as narrower formats offer a limited representable range, making intermediate values prone to overflow. 
However, once computed, their output is quantized to the storage format to serve as input to the next layer. 
Thus, downstream storage precision, not compute precision, provides a natural reference scale for the tolerable approximation error: error smaller than the storage format's quantization error is typically absorbed by quantization, yielding limited benefit from further refinement.
If the non-linear approximation algorithm yields $P$ correct bits, and the low-precision storage format offers $Q$ bits of precision, the two relative errors compose to first order as $\varepsilon_{\text{total}} \approx \varepsilon_P + \varepsilon_Q$~\cite{muller2018handbook}~\cite{emax}, where $\varepsilon_P = 2^{-P}$ and $\varepsilon_Q = 2^{-Q}$. 
We state that a primitive \textit{meets the precision target} when the approximation error falls below the quantization error introduced by the storage format, $\varepsilon_P < \varepsilon_Q$. Expressed in terms of bits of precision, this condition reduces to $P > Q$.

This is a local, worst-case criterion over each primitive's input domain, used to select and screen algorithms: it sets the approximation error we tolerate at the primitive's output, but it does not by itself bound \textit{task-level} accuracy, since errors may accumulate, cancel, or be attenuated across a full quantized network. We therefore validate the selected approximations end-to-end in Section~\ref{subsec:endtoend}.

We use bit-width as a format-level, scale-independent proxy for $Q$. For integer formats, excluding the sign bit, INT4 and INT8 provide 3 and 7 bits of precision, respectively.
For floating-point formats, the mantissa precision, including the leading bit, defines the quantization error: FP8 E4M3 delivers 4 bits, and FP8 E5M2 delivers 3.

\subsection{Algorithm Review and Selection}
\label{subsec:algorithms}
We evaluate candidate algorithms for executing non-linear operations against hardware cost and the precision target, discarding those that are either too costly or miss the target across every storage format; algorithms meeting the target only for some formats are retained and further validated empirically in Section~\ref{sec:results}.
\Gls{cordic}~\cite{cordic} computes them via iterative shift-and-add rotations requiring $n$ iterations for $n$ bits of precision, thus imposing an inconvenient trade-off between throughput and precision.
Padé approximation achieves high accuracy via a ratio of two polynomials, but the cost of 19 kGE and 6+ latency cycles for a precise floating-point divider~\cite{fpnew} alone leads us to rule it out.
Bit-level manipulations exploit the logarithmic structure of the IEEE 754 encoding to produce integer-arithmetic estimates at negligible cost, making them our preferred solution when they meet the precision target.
Polynomial approximations evaluated in Horner form~\cite{horner} correspond to a sequence of floating-point \gls{mac} operations, whose length sets the degree and whose coefficients depend on the target error metric; combined with domain reduction or piecewise approximation~\cite{pqa}, they keep the degree low without sacrificing accuracy, making it an alternative solution when bit-level manipulation is not viable.

Table~\ref{tab:approx} summarizes the selected algorithms and the corresponding constants we computed for each supported format.\\
The Schraudolph algorithm~\cite{schraudolph} approximates \texttt{exp} via a \gls{mac} operation with constants computed from the exponent bias, the mantissa width $m$, and the minimax correction factor $\sigma$~\cite{muller2018handbook}: $A = 2^m \cdot \log_2 e$ and $B = 2^m \cdot (\mathrm{bias} - \sigma)$.
The result is cast to an integer, and the bit pattern reinterpreted as a floating-point value.
We derive \texttt{cosh} as a modification of Schraudolph, from the identity ${0.5 \cdot (e^{x}+ e^{-x})}$: it sums two \texttt{exp} approximations, with $2^m$ subtracted from $B$ to incorporate the factor $0.5$.\\
From the identity $\log_2(1/\sqrt{x}) = -0.5 \cdot\log_2(x)$, the Quake III~\cite{quake3} \texttt{rsqrt} performs an integer subtraction from a constant $K$ of the input value shifted by $1$, and reinterprets the result as a floating-point number.
The constant $K$ is $1.5 \cdot 2^m \cdot (\mathrm{bias} - \sigma)$.
We derive \texttt{rec} as a modification of Quake III, exploiting instead the identity $\log_2(1/x) = -\log_2(x)$, with $K = \left\lfloor 2^{m+1} (\mathrm{bias} - \sigma) \right\rfloor.$
Finally, two Newton–Raphson iterations refine the \texttt{rsqrt} and \texttt{rec} seeds.\\
The periodicity of \texttt{sin} and \texttt{cos} prevents the use of bit-level manipulations.
However, their regularity over a reduced domain enables an efficient near-minimax polynomial approximation on $[-\pi/4, \pi/4]$.
A single floating-point multiply followed by a round-to-integer conversion defines the quadrant index $k$, while the reduced argument $r$ requires a single negative multiply-accumulate.
The two least significant bits of $k$ determine the sign and the polynomial approximation.\\
A Schraudolph-derived approximation of \texttt{tanh} misses the precision target for all storage formats; its high curvature variation and rapid saturation motivate a degree-2 Chebyshev approximation on $[-2,2]$, with the output clamped to $\pm1$ outside this interval.

\section{Architecture} 
\label{sec:architecture}

\subsection{RVV ISA extension for non-linear instructions}

\begin{table}[h]
\centering
\setlength{\tabcolsep}{3pt} % Reduces horizontal padding (default is 6pt)
\begin{tabular}{lccccccc}
\hline
\textbf{Instruction} & \textbf{[31:26]} & \textbf{25} & \textbf{[24:20]} & \textbf{[19:15]} & \textbf{[14:12]} & \textbf{[11:7]} & \textbf{[6:0]} \\
\hline
\texttt{vfexp.v}   & 010011 & vm & vs2 & 01001 & 001 & vd & 1010111 \\
\texttt{vfcosh.v}  & 010011 & vm & vs2 & 11000 & 001 & vd & 1010111 \\
\texttt{vfrsqrt.v} & 010011 & vm & vs2 & 10101 & 001 & vd & 1010111 \\
\texttt{vfrec.v}   & 010011 & vm & vs2 & 11100 & 001 & vd & 1010111 \\
\texttt{vfsin.v}    & 010011 & vm & vs2 & 01101 & 001 & vd & 1010111 \\
\texttt{vfcos.v}    & 010011 & vm & vs2 & 01100 & 001 & vd & 1010111 \\
\texttt{vftanh.v}  & 010011 & vm & vs2 & 11101 & 001 & vd & 1010111 \\
\hline
\end{tabular}
\caption{RVV non-linear primitive instructions and their encoding.}
\label{tab:insn}
\end{table}
PACE~\cite{pace} and Flex-SFU~\cite{flexsfu} introduce memory instructions to load pre-computed breakpoints and \gls{csr}-based instructions to trigger the desired operation, requiring instruction setup and overhead proportional to the number of supported partitions~\cite{pace,flexsfu}, and further complicating compiler optimizations~\cite{adit} due to the new \glspl{csr}. 
To avoid this, our \gls{isa} defines one self-contained arithmetic instruction per non-linear operation, adding no new \glspl{csr} or configuration instructions.

These instructions, as any \gls{rvv} arithmetic instruction, respect per-element masking via \textit{vm} and rely on the existing \textit{vtype} \gls{csr}: each operates on \textit{vl} elements of type \textit{vsew} grouped in \textit{LMUL} vector registers. 
They support FP32, FP16, and BF16, commonly used for non-linear function computation, and flag an illegal instruction in \textit{mcause} for any other type.

We encode them in the existing \gls{rvv} VFUNARY1 format (OP-V opcode \texttt{1010111}, \textit{funct3} \texttt{001}, \textit{funct6} \texttt{010011}), the same used by \textit{vfrsqrt7.v} and \textit{vfrec7.v}, where \textit{vs1} selects the non-linear function, while \textit{vs2} and \textit{vd} specify source and destination respectively.
Table~\ref{tab:insn} summarizes our encoding.

% Precision Sufficiency Table
\begin{table*}[ht]
\centering
\resizebox{\textwidth}{!}{%
  \renewcommand{\arraystretch}{1.2}   % <-- adjust this value
  \begin{tabular}{l|ccc|ccc|ccc}
  \hline
  \textbf{Compute} &
  \multicolumn{3}{c|}{\textbf{FP32}} &
  \multicolumn{3}{c|}{\textbf{BF16}} &
  \multicolumn{3}{c}{\textbf{FP16}} \\
  \hline
  \textbf{Storage} &
  INT8 & INT4 & FP8 E4M3 &
  INT8 & INT4 & FP8 E4M3 &
  INT8 & INT4 & FP8 E4M3 \\
  \hline
  \texttt{exp}   & $-$ & $[-87.99,89.45]$ & $[-87.99,89.45]$
                 & $-$ & $[-87.87,88.56]$ & $[-87.87,88.56]$
                 & $-$ & $[-10.40,33.96]$ & $[-10.40,33.96]$ \\
  \hline
  \texttt{cosh}  & $-$ & $[-87.99,89.45]$ & $[-87.99,89.45]$
                 & $-$ & $[-87.87,88.56]$ & $[-87.87,88.56]$
                 & $-$ & $[-10.40,33.96]$ & $[-10.40,33.96]$ \\
  \hline
  \texttt{rsqrt} & $\mathbb{R}_{>0}$ & $\mathbb{R}_{>0}$ & $\mathbb{R}_{>0}$
                 & $\mathbb{R}_{>0}$ & $\mathbb{R}_{>0}$ & $\mathbb{R}_{>0}$
                 & $\mathbb{R}_{>0}$ & $\mathbb{R}_{>0}$ & $\mathbb{R}_{>0}$ \\
  \hline
  \texttt{rec}   & $\mathbb{R}$ & $\mathbb{R}$ & $\mathbb{R}$
                 & $\mathbb{R}$ & $\mathbb{R}$ & $\mathbb{R}$
                 & $\mathbb{R}$ & $\mathbb{R}$ & $\mathbb{R}$ \\
  \hline
  \texttt{sin/cos}& $-$ & $[-\pi,\pi]$ & $[-\pi,\pi]$
                  & $-$ & $[-\pi,\pi]$ & $[-\pi,\pi]$
                  & $-$ & $[-\pi,\pi]$ & $[-\pi,\pi]$ \\
  \hline
  \texttt{tanh}  & $|x|\!<\!0.7$ & $\mathbb{R}$ & $\mathbb{R}$
                 & $|x|\!<\!0.7$ & $\mathbb{R}$ & $\mathbb{R}$
                 & $|x|\!<\!0.7$ & $\mathbb{R}$ & $\mathbb{R}$ \\
  \hline
  \end{tabular}%
}
\caption{Input domain over which each primitive meets the precision target, across primitives, compute formats, and storage formats. $-$ indicates that the target is not met anywhere in the domain; $\mathbb{R}$ and $\mathbb{R}_{>0}$ denote the entire valid domain.}
\label{tab:prec_suff}
\end{table*}

\subsection{Integration of non-linear instructions in an RVV processor}
We integrate our instructions into Spatz~\cite{spatz}, an open-source RISC-V embedded in-order issue, out-of-order execution vector processor, featuring four 64-bit SIMD lanes.
We report Spatz architecture in Figure \ref{fig:archit}.
Spatz recognizes non-linear instructions at decode and dispatches them to the \gls{vau} as any \gls{rvv} arithmetic operation.
To minimize area overhead and maximize throughput, a non-linear controller inside the \gls{vau} decomposes the non-linear instructions into multiple micro-operations executed back-to-back and scheduled such that multiple FPnew opgroups~\cite{fpnew} (see Figure~\ref{fig:archit}) may be concurrently active within a single cycle, as discussed in Section~\ref{subsec:nlc}.
Since Spatz issues in-order but completes out-of-order, the existing scoreboard locks the destination register of non-linear operations for multiple cycles until the \gls{vau} signals completion, thus preventing read-after-write and write-after-write hazards.

\subsection{Non-linear Controller}
\label{subsec:nlc}
Figure \ref{fig:archit} illustrates the \gls{vau} and the non-linear controller.
The non-linear controller contains a small, dedicated \gls{fsm} for each supported instruction, except for the \textit{vfsin.v} and \textit{vfcos.v}, which share a single \gls{fsm} as their execution differs only in the applied quadrant-index offset $k$.

When the Spatz controller dispatches a non-linear instruction, the corresponding \gls{fsm} is activated based on the decoded \textit{vs1} field, while all other \glspl{fsm} remain idle.
Then, each \gls{fsm} orchestrates a multi-cycle computation by performing three tasks on every cycle: \textit{operand selection}, \textit{operation selection}, and \textit{state advancement}.

For \textit{operand selection}, the \gls{fsm} drives multiplexer select signals that route the appropriate operands to the corresponding sub-unit.
In the first cycle, the operands are typically the source vector elements and a constant fixed by the algorithms listed in Table \ref{tab:approx}, hardcoded locally to avoid the area and routing overhead of a separate ROM or coefficient memory. 
As each of the three supported formats requires $11$ unique scalar constants, the hardcoded storage amounts to $704$ bits.
In subsequent cycles, the \gls{fsm} feeds intermediate results back through the pipeline alongside the required hardcoded constants.
A register per lane captures the FPnew output at the end of each iteration and makes it available as an input operand for the next cycle.
These registers store the Horner accumulator during polynomial evaluation, the reduced argument after domain reduction, the Newton–Raphson iterates for reciprocal and reciprocal square root, the integer part for exponential reconstruction, or the quadrant index k for trigonometric instructions.
When no non-linear instruction is executing, the multiplexers pass the \gls{vrf} operands through unchanged, preserving full backward compatibility with existing vector instructions.

For the \textit{operation selection}, the \gls{fsm} sets the \gls{vau} operation code to select the required arithmetic unit.
The \gls{fma} performs polynomial evaluations, addition or subtraction for domain reduction, and multiplication for scaling.
The COMP unit evaluates the magnitude of the input operand for piecewise boundary checks, enabling the \gls{fsm} to select between the clamped constant ($\pm 1$) and the polynomial evaluation path for the \textit{vftanh.v} instruction.
The CONV unit handles casting and bit reinterpretations during bit-level manipulation algorithms.
The integer unit executes integer arithmetic operations and bit-level manipulations.

Finally, during the \textit{state advancement}, the \gls{fsm} progresses through the next steps of the algorithms listed in Table~\ref{tab:approx}, until completion.
Then, the result is handed to the \gls{vau} output to follow the same write-back path as any arithmetic instruction.

This approach keeps the area overhead confined to control logic and a small number of registers, while the expensive datapath resources are shared with vector arithmetic instructions.
\section{Experimental Results}
\label{sec:results}

% Model evaluation
\begin{table*}[ht]
\centering
\renewcommand{\arraystretch}{1.3}
\resizebox{\textwidth}{!}{%
\begin{tabular}{l|c|c|c|c|c|c|c}
\hline
\multicolumn{2}{c|}{} & \multicolumn{6}{c}{\textbf{Compute / Storage}} \\
\cline{3-8}
\textbf{Model} & \textbf{Metric} &
\makebox[1.8cm]{FP32 / FP32} &
\makebox[1.8cm]{FP32 / FP8} &
\makebox[1.8cm]{FP32 / INT4} &
\makebox[1.8cm]{FP32 / INT8} &
\makebox[1.8cm]{BF16 / INT8} &
\makebox[1.8cm]{FP16 / INT8} \\
\hline
RoBERTa & Acc.\% $\uparrow$ & 94.15 & 93.92 (94.04) & 94.04 (94.15) & 93.22 (94.15) & 93.35 (93.58) & 93.12 (93.58) \\
Qwen2-0.5B & PPL $\downarrow$ & 17.33 & 18.57 (18.59) & 18.97 (18.97) & 17.45 (17.45) & 17.50 (17.46) & 17.48 (17.45) \\
DeiT-Tiny & Acc.\% $\uparrow$ & 92.80 & 92.13 (92.63) & 91.53 (92.23) & 92.30 (92.70) & 92.67 (92.83) & 92.47 (92.80) \\
\hline
\end{tabular}%
}
\caption{Model performance across different compute/storage formats. Values are presented as Approx (Exact), where Exact uses exact non-linear functions in the same configuration; FP32/FP32 is the unquantized baseline. PPL = Perplexity, Acc. = Accuracy.}
\label{tab:model_performance}
\end{table*}

\subsection{Primitive-Level Precision Evaluation}
We evaluate whether each algorithm in Table~\ref{tab:approx} meets the precision target set by the model's storage format (the precision at which the primitive's output is ultimately retained), complementing this primitive-level analysis with the task-level validation in Section~\ref{subsec:endtoend}.
For each supported compute format (FP32, BF16, FP16), we compute $P(x) = -\log_2 \epsilon(x)$~\cite{emax}, where $\epsilon(x) = |\tilde{f}(x) - f(x)|/(|f(x)| + \delta)$ is the relative error against the \textit{mpmath} reference $f$ and $\delta$ regularizes $\epsilon(x)$ as $f(x) \to 0$, excluding inputs where $f(x)$ overflows or underflows the target format.
Table~\ref{tab:prec_suff} reports the input domain over which our approximations meet the precision target.

For FP8 and INT4, the Schraudolph \gls{mac} overflow limits the range over which \texttt{exp} and \texttt{cosh} meet the precision target. 
This range is narrower still for the FP16 compute format compared to FP32 and BF16 due to its smaller exponent.
For INT8, the bits of precision of \texttt{exp} and \texttt{cosh} are always lower than the required 7 bits. 
Similarly, \texttt{sin} and \texttt{cos} meet the target in the $[-\pi,\pi]$ domain for FP8 and INT4, but not for INT8.
Unlike previous functions, \texttt{rec} and \texttt{rsqrt} meet the target across their entire valid input domains for all evaluated compute and storage formats.
Finally, \texttt{tanh} meets the target across the whole domain for FP8 and INT4, but for INT8 only where $|x|<0.7$ (Table~\ref{tab:prec_suff}); moreover, for $|x|\ge2$ the output is clamped to $\pm 1$.

\subsection{End-to-end Validation}
\label{subsec:endtoend}
We validate the selected approximations end-to-end on RoBERTa (SST-2, $N=872$), Qwen2-0.5B (WikiText-2, $N=583$, 512-token sequences, $>298$k tokens), and DeiT-Tiny (Imagewoof, $N=3929$, 10-way restricted-argmax), patching activation functions, normalization layers, and rotary embeddings with our approximated primitives. 
Table~\ref{tab:model_performance} reports accuracy/perplexity across compute and storage formats, comparing approximate, exact, and baseline implementations.

For FP8 and INT4, where the target is met, approximated functions track exact ones closely across all three models.
Note that, at INT4, the residual gap from the FP32 baseline is driven by quantization itself, not by our approximations, as exact and approximate functions degrade nearly identically. 

For INT8, several functions (\texttt{exp}, \texttt{sin}, \texttt{cos}, \texttt{tanh}) do not meet the precision target, yet task-level degradation stays $<1\%$ across all three models: missing the target therefore does not necessarily translate into task-level degradation, and the target is conservative here. 
We indeed use the target to guide algorithm selection, not as a predictor of task-level loss. 
For Qwen2-0.5B, INT8 perplexity is identical between approximate and exact functions (17.45), confirming its rise over the FP32 baseline stems from quantization, not approximation.

Overall, these results show that the selected approximations preserve task-level accuracy to within about $1\%$ of the exact implementations on the evaluated workloads, motivating their extension into an \gls{rvv} context.

\subsection{ISA evaluation}
% SW baseline vs HW baseline, just cycle runtime.
% ISA evaluation
\begin{figure}[h]
    \centering
    \includegraphics[width=0.45\textwidth]{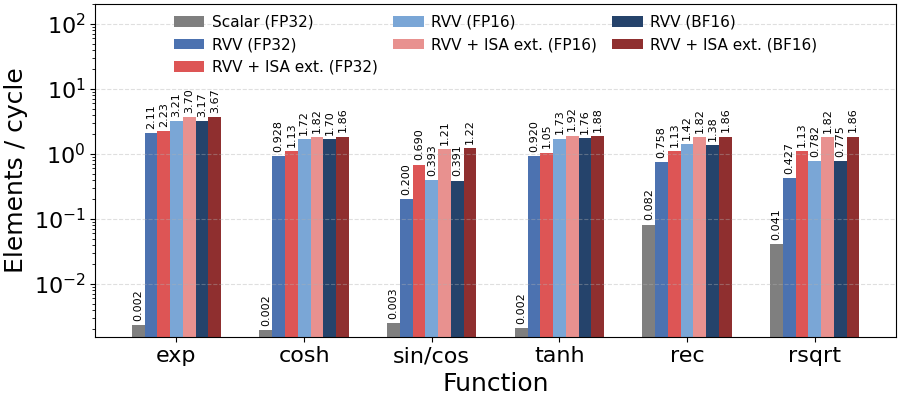}
    \caption{Instruction throughput on 1024 test vectors.}
    \label{fig:isa_eval}
\end{figure}
To evaluate our \gls{isa}, we measure throughput via cycle-accurate \gls{rtl} simulations with QuestaSim 2021.3 on 1024 test vectors, matching the vector count used by Bavier et al.~\cite{bavier}.
We compare against a \texttt{math.h} scalar baseline, following PACE~\cite{pace}, and an \gls{rvv} baseline, following Flex-SFU~\cite{flexsfu}. 
For the latter, we use a hand-optimized \gls{rvv} implementation, manually tuned to maximize register utilization, minimize spilling, and reduce pipeline stalls on the Spatz core.
Figure \ref{fig:isa_eval} shows our results.

The highest speedups are for the trigonometric instructions \textit{vfsin.v} and \textit{vfcos.v}.
Indeed, the \gls{rvv} software baseline for those instructions requires range reduction, two polynomial evaluations, quadrant-based selection, and sign correction, each of which requires one or more RVV instructions. 
Our \gls{isa} instead collapses this entire sequence into a single multi-cycle instruction, with multiple FPnew opgroups concurrently active within a cycle where needed. 
By keeping intermediate values internal rather than as live vector registers, it eliminates the instruction overhead of intermediate operations and the register spilling that caps the baseline at \textit{LMUL}=$4$, enabling an increase to $8$ to better amortize the operations' latency.

Also noteworthy is the speedup of the \textit{vfrsqrt.v} due to the parallel execution of integer shift-subtract, cast, and floating-point refinement passes, and the reduced instruction fetch and decode overhead for the intermediate operations.

Conversely, \textit{vfexp.v} shows the smallest speedup, as the Schraudolph approximation requires only a \gls{mac} and a type reinterpretation, which are already very efficient in the \gls{rvv} software baseline, leaving limited room for hardware acceleration to further reduce the instruction count.

Overall, the \gls{isa} extension improves the throughput between $ 1.05\times$ and $ 3.45\times$ compared to an optimized \gls{rvv} baseline and $ 13.78\times$ and $ 1115\times$ compared to the \texttt{math.h} scalar baseline.

% Comparison
\begin{table*}[t]
\centering
\begin{threeparttable}
\resizebox{\textwidth}{!}{%
\begin{tabular}{@{}l p{3.2cm} p{3.2cm} p{3.2cm} p{3.2cm} p{3.5cm}@{}}
\toprule
\textbf{Metric} & \textbf{PACE~\cite{pace}} & \textbf{Vexp~\cite{vexp}} & \textbf{Flex-SFU~\cite{flexsfu}} & \textbf{Bavier et al.~\cite{bavier}} & \textbf{This Work} \\
\midrule

\textbf{ISA model} & 
CSR-based scalar & 
Packed-SIMD & 
CSR-based RVV & 
No ISA extension & 
\textbf{RVV} \\

\addlinespace
\textbf{Accuracy} & 
$<$0.2\% accuracy loss on CNN/Vision/LLM workloads & 
$\sim$4\% max relative error vs. BF16 reference & 
$<$0.1\% top-1 drop for 90\% of 700+ evaluated models & 
$<$1\,ULP max error vs.\ FP64 reference & 
$<$1\% accuracy loss on NLP/Vision/LLM quantized workloads \\

\addlinespace
\textbf{Runtime Performance} & 
$7.6\text{ GFLOPS}$\newline 750$\times$ vs.\ \texttt{math.h}\newline 65$\times$ vs.\ SW PwPA & 
$0.45\text{ GFLOPS}$\newline 33.7--78.4$\times$ vs.\ \texttt{math.h}\newline 4.1--9.3$\times$ vs.\ SW PwPA &
$4.8\text{ GFLOPS}$\newline 12.5--42.8$\times$ vs.\ \texttt{math.h}\newline 2.1--5.4$\times$ vs.\ SW PWL &
N/A\tnote{b}\newline 5.9--11.7$\times$ vs.\ \texttt{math.h}\newline  & 
\textbf{7.6--26.7 GFLOPS}\newline $13.78--1115\times$ vs.\ \texttt{math.h}\newline \\

\addlinespace
\textbf{Area overhead (per FPU)} & 
87\,kGE  & 
8\,kGE & 
31\,kGE\tnote{a} & 
N/A\tnote{b} & 
\textbf{25\,kGE} \\

\addlinespace
\textbf{Tech.} & 
12\,nm GF12LP+ & 
12\,nm GF12LP+ & 
28\,nm & 
N/A\tnote{b} & 
12\,nm GF12LP+ \\

\addlinespace
\textbf{Max Freq. (TT, 0.8V, 25°C)\tnote{c}} & 
0.95\,GHz & 
1.15\,GHz & 
0.7\,GHz\tnote{a} & 
N/A\tnote{b} & 
1.2\,GHz \\

\addlinespace
\textbf{Energy Efficiency} & 
5\,pJ/Op  & 
6.4\,pJ/Op & 
5.6\,pJ/Op\tnote{a} & 
N/A\tnote{b} & 
\textbf{2.4\,pJ/Op} \\

\bottomrule
\end{tabular}%
}
\begin{tablenotes}\footnotesize
\item[a] We rescale metrics as proposed here\cite{sarangi2021deepscaletool}, using a area scale factor of $4$, a delay scale factor of $1.38$, and an energy scale factor of $1.85$.
\item[b] Software (RVV-native) implementation without dedicated hardware.
\item[c] We report results under typical corner (TT, 0.8V, 25°C) for comparison with prior work.
\end{tablenotes}
\end{threeparttable}
\caption{Comparison with state-of-the-art non-linearity acceleration approaches.}
\label{tab:soa_comparison}
\end{table*}

\subsection{PPA Analysis}
\begin{figure}[h]
    \centering
    \includegraphics[width=0.45\textwidth]{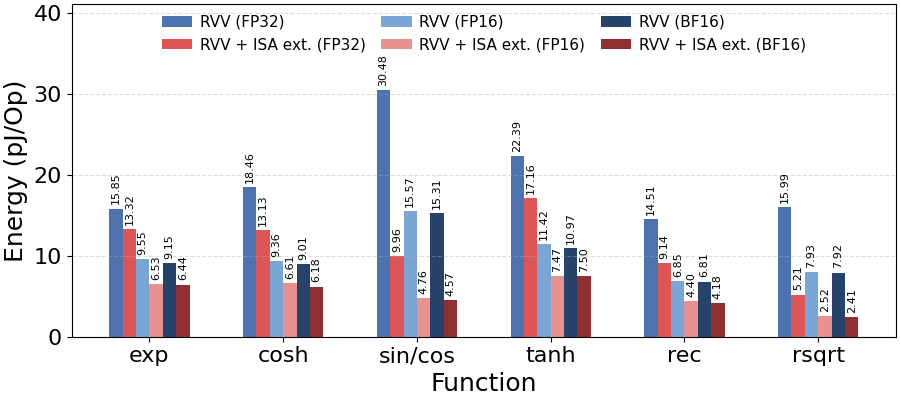}
    \caption{Energy consumption per instruction.}
    \label{fig:energy_eval}
\end{figure}
To evaluate our hardware implementation of the non-linear \gls{isa} extension, we perform a complete \gls{ppa} analysis.
Specifically, we conduct the physical implementation of a dual-core Spatz cluster with 128 KB \gls{tcdm} in a $0.88$ mm $\times$ $0.92$ mm die area using Synopsys Fusion Compiler 2022.03 with the GlobalFoundries’ 12LP+ FinFET technology under worst-case conditions (SS corner, 0.72 V, 125°C).

The dual-core Spatz cluster achieves 63\% cell-density utilization and incurs an overhead of approximately 196 kGE (4.8\% of the baseline cluster) with no timing degradation compared to the baseline.
With four \gls{fpu} lanes per core, the non-linear controller costs only 25 kGE per \gls{fpu} on average (15\% of the baseline \gls{fpu}).
Indeed, it reuses \gls{vau} datapath resources and adds only control \glspl{fsm}, hardcoded coefficients, operand multiplexers, and a few intermediate result registers.

To estimate energy efficiency, we perform parasitics-annotated gate-level netlist simulations using Synopsys PrimeTime 2022.03 under typical conditions (TT corner, 0.8 V, 25°C).
We plot the results in Figure \ref{fig:energy_eval}.
The instructions that benefit most from hardware acceleration over the optimized \gls{rvv} software baseline also exhibit the largest energy savings ($-67\%$ for \textit{vfsin.v}, \textit{vfcos.v}, and \textit{vfrsqrt.v}), achieving a minimum of $5.21$ pJ/Op for the FP32 format. 
With 16-bit formats, energy per instruction roughly halves and savings reach $-70\%$ for \textit{vfsin.v} and \textit{vfcos.v}, with a minimum of $2.41$ pJ/Op 
for BF16 \textit{vfrsqrt.v}.

\subsection{Comparison with State-of-the-Art}
Table \ref{tab:soa_comparison} compares our work with current state-of-the-art programmable solutions for non-linear operators.

Unlike PACE and Flex-SFU, which define \gls{csr}-based non-linear instructions that require coefficients to be loaded via dedicated memory instructions, our solution targets self-contained instructions, similarly to Vexp, thus reducing instruction setup overhead and avoiding additional \glspl{csr} which compromise compiler optimizations.
Nonetheless, while Vexp introduces a BF16 packed-SIMD non-linear \texttt{exp} instruction, our \gls{isa} extension provides \gls{rvv} instructions across three data types (FP32, BF16, FP16) for seven non-linear primitives from which higher-level non-linear operators are built, improving flexibility as model-level non-linear operators evolve.

Additionally, our work, guided by precision targets set by the storage format, aims to improve \gls{ppa} rather than achieving high precision. PACE achieves less than 0.2\% accuracy loss on AI workloads, Flex-SFU targets 0.1\% top-1 drop for 90\% of evaluated models, while Bavier et al. ensure near-FP64 precision. 
Our \gls{isa}, instead, targets quantized inference, tolerating up to $1\%$ accuracy loss relative to exact non-linear functions across three models and all evaluated formats.

This key decision, however, combined with the reuse of the existing datapath, and the concurrent execution of micro-operations across FPnew opgroups, enables our solution to outperform previous work in terms of \gls{ppa}.
Compared to PACE, our implementation reduces area overhead by $72\%$, saves up to $50\%$ of the energy, and improves \text{GFLOPS} up to $3.5\times$, sustaining 20\% higher frequency.
Although Flex-SFU is implemented in 28 nm technology, the improvement in the \gls{ppa} metrics of our work with respect to Flex-SFU follows a trend similar to PACE after rescaling the metrics: our implementation reduces area overhead by $20\%$, saves up to $57\%$ of the energy, and improves \text{GFLOPS} up to $5.5\times$.
Bavier et al., instead, report only relative software performance speedups without disclosing underlying hardware details.
Finally, Vexp tolerates a higher relative error than other state-of-the-art solutions while sustaining an operating frequency comparable to ours.
However, Vexp adds 8 kGE (vs. 25 kGE) to support only \texttt{exp} in BF16, consuming $2.7\times$ more energy and delivering $16\times$ lower \text{GFLOPS} than ours.
\section{Conclusion} 
\label{sec:05_conclusion}
We presented a self-contained RVV ISA extension for quantization-aware non-linear primitives in AI inference, where the storage format sets an operator-level precision target for algorithm selection, with $<$1\% task-level accuracy loss vs. exact functions on RoBERTa, DeiT-Tiny, and Qwen2-0.5B.

% \section*{Acknowledgment}

% The preferred spelling of the word ``acknowledgment'' in America is without 
% an ``e'' after the ``g''. Avoid the stilted expression ``one of us (R. B. 
% G.) thanks $\ldots$''. Instead, try ``R. B. G. thanks$\ldots$''. Put sponsor 
% acknowledgments in the unnumbered footnote on the first page.
\section*{Acknowledgment}
% Hidden for double-blind review.
This work has received funding from the Swiss State Secretariat for Education, Research, and Innovation (SERI) under the SwissChips initiative.
\newpage
\bibliographystyle{IEEEtran}
\bibliography{src/main}
\end{document}